\documentclass[10pt, conference, letterpaper]{IEEEtran}
\IEEEoverridecommandlockouts
\usepackage{cite}
\usepackage{amsmath,amssymb,amsfonts}
\usepackage{booktabs}
\usepackage{multirow}
\usepackage{makecell}
\usepackage{bm}
\usepackage{graphicx}
\usepackage{textcomp}
\usepackage{xcolor}
\usepackage{xspace}
\usepackage{dblfloatfix}
\usepackage{placeins}

\usepackage[
    colorlinks=true,
    citecolor=blue,
    linkcolor=blue,
    urlcolor=blue
]{hyperref}

\newcommand{\sysname}{S-Wave\xspace}

\def\BibTeX{{\rm B\kern-.05em{\sc i\kern-.025em b}\kern-.08em
    T\kern-.1667em\lower.7ex\hbox{E}\kern-.125emX}}
\begin{document}

\title{\huge \sysname: An End-to-End Channel-Conditioned\\Neural Transceiver with Waveform Synthesis
}

\author{%
\IEEEauthorblockN{Hanwen~Zhang\textsuperscript{1}, Yunfan~Leng\textsuperscript{3}, Bo~Yuan\textsuperscript{2}, Zhenlin~An\textsuperscript{3}, and Haijian~Sun\textsuperscript{1}}
\IEEEauthorblockA{\small\begin{tabular}[t]{@{}c@{}}
\textsuperscript{1}School of Electrical and Computer Engineering, University of Georgia\\
\textsuperscript{2}Department of Electrical and Computer Engineering, Rutgers University\\
\textsuperscript{3}School of Computing, University of Georgia
\end{tabular}}}
\IEEEaftertitletext{\vspace{-12pt}}
\hypersetup{pdfauthor={Hanwen Zhang, Yunfan Leng, Bo Yuan, Zhenlin An, Haijian Sun}}

\maketitle

\begin{abstract}
Neural transceivers are emerging as a promising approach to automatically adapt wireless communication to increasingly diverse and dynamic propagation environments. However, most existing designs remain built around hand-engineered communication modules and predefined waveform structures, which constrain end-to-end optimization and limit their ability to fully exploit changing channel conditions. To address this limitation, we present \sysname, to our knowledge the first end-to-end channel-adaptive neural transceiver that directly generates time-domain waveforms from coded bits and recovers the transmitted bits from received signals. Using channel-response and mobility information, \sysname jointly optimizes waveform synthesis and decoding, allowing it to discover signaling strategies tailored to different multipath channels and user speeds. With estimated channel responses, \sysname reduces mean bit error rate (BER) relative to SOTA model by $25.1\%$ on statistic channels and $22.1\%$ across nine unseen ray-tracing scenarios. We further implement \sysname on a SDR testbed and evaluate it over real-world  channels. \sysname requires $2.73$~dB less transmit power than OFDM to achieve a mean BER of $10^{-3}$ in measured-channel experiments.
\end{abstract}

\vspace{-3mm}
\section{Introduction}
From single-carrier modulation and spread-spectrum signaling to orthogonal frequency-division multiplexing (OFDM), major advances in wireless communications have relied on carefully engineered waveforms and modular transceiver algorithms~\cite{o2017introduction}. Traditional waveform design combines engineering experience and mathematical derivation with a pipeline that separately configures waveform construction, pilot placement, channel estimation, equalization, and demapping. This paradigm now faces two challenges.
First, mapping bits to waveforms and recovering them involves multiple interdependent processing stages, making joint optimization inherently difficult.
Second, wireless environments are increasingly diverse: propagation varies across time, frequency, mobility, and space, making it difficult and costly to design and validate an efficient waveform tailored to each fine-grained channel condition.~\cite{honkala2021deeprx}. Together, these challenges call for a more effective scalable waveform-design paradigm.

\begin{figure}[t!]
    \centering
    \includegraphics[width=\columnwidth]{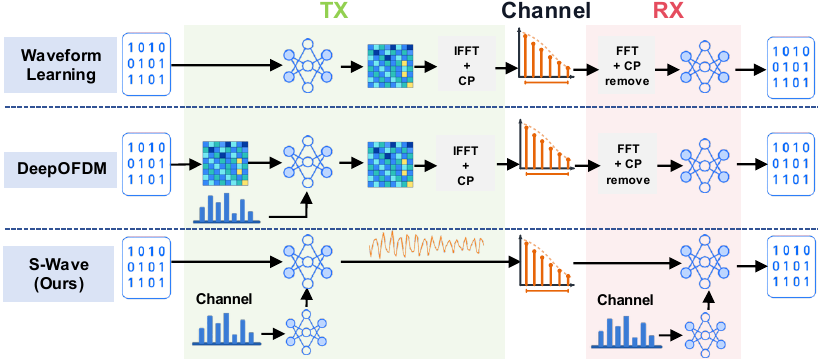}\vspace{-3mm}
    \caption{\textbf{Comparison with SOTA Works.} \textnormal{(1) Prior waveform learning learn selected modules within fixed OFDM structures \cite{goutay2021learning}. 
(2) DeepOFDM adds channel information but retains the OFDM pipeline \cite{ankireddy2025deepofdm}. 
(3) \sysname uses condition networks to inject channel features throughout the neural transmitter and receiver for end-to-end waveform synthesis and decoding.}}
    \vspace{-8mm}
    \label{fig:method_compare}
\end{figure}

Early neural transceivers aimed to discover a general signaling strategy that minimizes BER across different channels by training the transmitter and receiver jointly, typically as a communication autoencoder~\cite{o2017introduction}. Although effective over simple channel models such as AWGN and flat fading, these direct end-to-end designs become difficult to optimize under realistic complex channels (i.e., frequency-selective, mobility). To solve this problem, as summarized in Fig.~\ref{fig:method_compare},  subsequent waveform learning work therefore introduced hybrid architectures that retain selected OFDM operations, such as QAM modulation, FFT/IFFT, and the cyclic prefix (CP), while replacing other modules with neural networks~\cite{honkala2021deeprx,ait2022waveform,ait2021trimming,goutay2021learning}. These predefined structures simplify learning over complex multipath channels, but also constrain the learned components to operate within a fixed waveform design, which may limit the gains from jointly optimizing the transmitter and receiver.

Ideally, however, an effective waveform strategy should adapt to the propagation environment rather than remain fixed across all channels. More recent channel-aware designs like DeepOFDM~\cite{ankireddy2025deepofdm}, explicitly input channel information to trainable transceiver modules so that the waveform can adapt to the current channel. However, existing methods use channel information in two limited ways. Some directly concatenate it with payload bits as input~\cite{ankireddy2025deepofdm}, despite their fundamentally different roles, bits encode random discrete information, whereas continuous channel features embed physical propagation information should control waveform generation. Others use the channel only to adjust a small set of predefined communication parameters~\cite{greidi2026deepofw}, providing indirect and restricted adaptation rather than directly modulating the transceiver’s continuous latent representations.

State-of-the-art conditional generative models for image and audio learn the entire generation process end to end, allowing them to discover more effective output structures without relying on predefined pipelines~\cite{perez2018film,peebles2023scalable}.
Inspired by this capability, we ask whether end-to-end learning can enable a neural transceiver to leverage channel information to discover and synthesize waveform structures suited to different propagation environments.
We therefore introduce \sysname, a unified end-to-end neural transceiver that uses channel information to adapt waveform synthesis and receiver processing across different propagation conditions. This design allows channel-specific signaling strategies to emerge without being constrained by predefined waveform structures. Realizing this vision requires addressing three key challenges:

\textit{(1) Learning long bit-to-waveform mappings under complex channel conditions.}
Directly mapping numerous coded bits to a waveform and recovering them after complex channel impacts creates a long sequence-to-sequence problem. Multipath and mobility spread information across time, causing different parts of the transmitted waveform to overlap at the receiver and requiring the network to model their joint dependencies. Processing each bit independently would also incur substantial computational cost. To address these challenges, \sysname groups neighboring coded bits into compact tokens, processes them with a temporal residual network, and learns to resize the resulting sequence to the required waveform length. The receiver performs the inverse transformation, enabling efficient long-sequence processing and recovery under complex mulitpath channel interference.

\textit{(2) Generalizing waveform adaptation across
propagation environments.}
Wireless channels exhibit diverse multipath structures and mobility patterns, making it challenging to develop a single transceiver that adapts to both familiar and previously unseen propagation conditions.
To address this challenge, \sysname learns to extract high-dimensional features from channel responses and mobility information and injects them into every residual block of the transmitter and receiver, enabling fine-grained adaptation of waveform synthesis
and decoding to individual channel realizations.
We further train \sysname over diverse randomized channel profiles and user speeds, encouraging the model to learn the underlying relationship between propagation characteristics and signaling strategies that generalizes beyond the channels encountered during training.

\textit{(3) Operating with imperfect and outdated channel information.}
In practical wireless systems, channel estimation errors and feedback latency make it difficult to maintain accurate and up-to-date channel information
at both endpoints.
To address this challenge, \sysname employs a feedback protocol that allows the transmitter and receiver to operate with updated channel estimates.
Moreover, we train \sysname over time-varying channels with only partial observations of their temporal evolution, forcing the transceiver to
learn waveform strategies that are robust to unobserved channel variations.
Such training can enable the transmitter to develop implicit pilot structures and the receiver to exploit information embedded in the received waveform to compensate for incomplete channel
knowledge.

We implement \sysname in simulation and on a real-world
software-defined radio (SDR) testbed and evaluate it
in three complementary settings.
First, under a 3GPP statistical channel model, \sysname reduces mean BER by $25.1\%$ compared with the state-of-the-art neural transceiver DeepOFDM.
Second, across more than 140,000 frames from nine unseen ray-tracing scenarios, \sysname
reduces mean BER by $22.1\%$ over DeepOFDM without any fine-tuning, demonstrating its generalization to
unseen propagation environments.
Finally, we validate \sysname through real-world channel measurements and over-the-air (OTA) transmissions.
On measured real indoor channels, \sysname requires $2.73$~dB less transmit power than OFDM to achieve
a mean BER of $10^{-3}$ at the same data rate.

\section{Related Work}
\label{sec:related}
\noindent\textbf{Neural Transceivers.} Early communication autoencoders jointly learned modulation and detection over simplified channel models~\cite{o2017introduction}. Subsequent studies extended neural processing to channel estimation, equalization, and demapping~\cite{honkala2021deeprx}, as well as constellation shaping and waveform optimization~\cite{ait2022waveform,goutay2021learning}. Pilot- and CP-free designs further demonstrated that neural transceivers can learn implicit reference structures and reduce conventional signaling overhead~\cite{ait2021trimming,ye2021deep,cheng2025adaptivee2e}. However, many existing designs still retain predefined OFDM modules and intermediate signal representations, restricting joint optimization of the complete transceiver. \sysname directly learns the mapping from coded bits to time-domain IQ samples and from received samples to coded-bit LLRs.

\noindent\textbf{Channel-Aware Neural Transceivers.}
Channel-aware neural transceivers exploit channel information to adapt signaling and decoding strategies to individual channel realizations. Early studies explored such adaptation over fading MIMO channels~\cite{o2017deep,ji2019convae}, with limited consideration of multipath delay spread and mobility-induced channel variations. More recently, DeepOFDM~\cite{ankireddy2025deepofdm} jointly learns modulation and detection within an OFDM resource grid, while DeepOFW~\cite{greidi2026deepofw} adapts its waveform matrix and detector to channel responses. Although these approaches demonstrate the benefits of channel-aware processing, they either employ relatively simple conditioning techniques or adapt only a limited set of parameters. Such limitations may prevent effective exploitation of channel information across diverse propagation conditions. \sysname employs layer-wise condition injection throughout the transmitter and receiver, enabling fine-grained adaptation of waveform synthesis and bit recovery to changing channel conditions.

\section{Preliminaries: Conventional  Transceiver}
\label{subsec:preliminaries}

We first establish the necessary background and notation through a conventional coded baseband communication pipeline. Information bits are encoded into coded bits, mapped to a transmit waveform, propagated through the wireless channel, and finally converted into coded-bit LLRs at the receiver. Formally, let $\mathbf{b}=[b_0,\ldots,b_{K-1}]^{\top}\in\{0,1\}^{K}$ denote the $K$ information bits in one transmission block, where $(\cdot)^{\top}$ denotes transpose. A FEC encoder with code rate $R_c=K/N_b$ maps $\mathbf{b}$ to coded bits
\begin{equation}
    \mathbf{c}=f_{\rm enc}(\mathbf{b}),\quad
    \mathbf{c}\in\{0,1\}^{N_b}.
    \label{eq:outer-code}
\end{equation}
Here, $N_b$ is the coded-bit block length, $\mathbf{c}=[c_0,\ldots,c_{N_b-1}]^{\top}$ is the coded-bit vector, and the corresponding soft-input FEC decoder is denoted by $f_{\rm dec}$.

The coded-bit vector is then converted by the transmitter into a complex time-domain waveform $\mathbf{x}$. We represent this complete transmitter-side mapping abstractly as
\begin{equation}
\mathbf{x}=f_{\boldsymbol{\eta}}^{\rm tx}(\mathbf{c})
    \in\mathbb{C}^{N_x}.
    \label{eq:conventional-tx}
\end{equation}
Here, $f_{\boldsymbol{\eta}}^{\rm tx}$ is the conventional transmitter mapping, and $\boldsymbol{\eta}$ denotes a fixed transceiver configuration within a selected waveform family. For example, an OFDM configuration fixes the modulation order, pilot pattern, IFFT/FFT transform, CP length, and frame structure. The transmit waveform length $N_x$ denotes the number of complex time-domain IQ samples in one transmission block, with $\mathbf{x}=[x_0,\ldots,x_{N_x-1}]^{\top}$. Here, $x_t$ denotes the $t$-th complex IQ sample of the finite-duration waveform $\mathbf{x}$, where $0\le t<N_x$. The signal then propagates through a time-varying frequency-selective channel, whose sample-domain linear convolution is
\begin{equation}
    y_t =
    \sum_{\tau=\tau_{\min}}^{\tau_{\max}}
    h_{t,\tau}x_{t-\tau} + w_t,\quad
    t=0,\ldots,N_y-1.
    \label{eq:channel}
 \end{equation}
Here, $h_{t,\tau}$ is the complex channel tap at time $t$ and integer delay $\tau$, while $\tau_{\min}$ and $\tau_{\max}$ are the minimum and maximum discrete channel delays. Each term $x_{t-\tau}$ is a delayed copy of the transmitted sequence, and the sum over multiple nonzero taps produces delay spread; the dependence of $h_{t,\tau}$ on $t$ additionally captures temporal channel variation. The vector $\mathbf{h}_{t}=[h_{t,\tau_{\min}},\ldots,h_{t,\tau_{\max}}]^{\top}$ collects the channel taps at time $t$, and $w_t\sim\mathcal{CN}(0,N_0)$ is complex AWGN with variance $N_0$ per received sample. The samples $y_t$ form the received vector $\mathbf{y}=[y_0,\ldots,y_{N_y-1}]^{\top}\in\mathbb{C}^{N_y}$. The received length $N_y$ includes the delay-spread tail: $N_y=N_x+\tau_{\max}-\tau_{\min}$, which reduces to $N_y=N_x+\tau_{\max}$ for a causal channel with $\tau_{\min}=0$. A conventional receiver then applies channel estimation, synchronization, equalization, and demapping to produce coded-bit LLRs,
\begin{equation}
    \boldsymbol{\lambda}=f_{\boldsymbol{\eta}}^{\rm rx}(\mathbf{y})
    \in\mathbb{R}^{N_b}.
    \label{eq:conventional-rx}
\end{equation}
Here, $f_{\boldsymbol{\eta}}^{\rm rx}$ is the corresponding conventional receiver mapping under the same fixed configuration $\boldsymbol{\eta}$ and includes the receiver-side estimation and signal-processing operations applied to $\mathbf{y}$. The vector $\boldsymbol{\lambda}=[\lambda_0,\ldots,\lambda_{N_b-1}]^{\top}$ contains decoder-compatible coded-bit LLR estimates, where $\lambda_i$ estimates $\log\!\left[\Pr(c_i=1\mid\mathbf{y})/\Pr(c_i=0\mid\mathbf{y})\right]$. We adopt the bit-1-positive convention, so that $\lambda_i>0$ favors $c_i=1$. 

\begin{figure}[t!]
    \centering
    \includegraphics[width=\columnwidth]{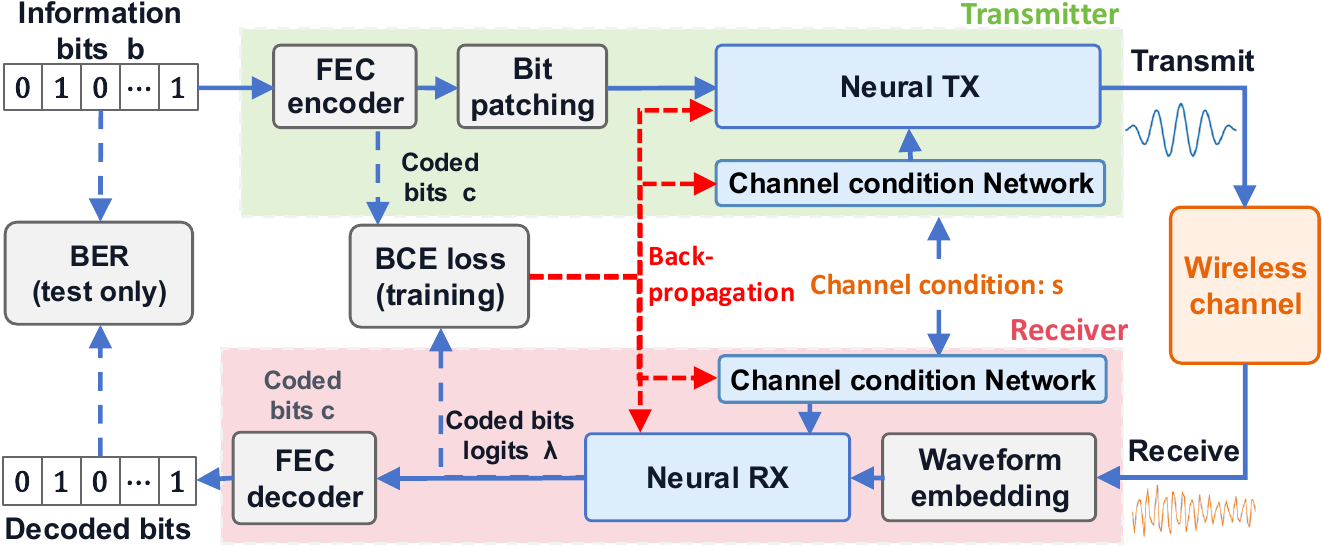}\vspace{-3mm}
    \caption{\textbf{End-to-end architecture of \sysname.} \textnormal{The neural transmitter maps FEC-coded bit patches directly to a time-domain IQ waveform, and the neural receiver converts the received waveform into coded-bit logits for FEC decoding. Both are conditioned on the channel state and jointly trained end to end using BCE loss.}}
    \vspace{-5mm}
    \label{fig:overall_data_condition_flow}
\end{figure}

\section{Channel Conditioned Neural Transceiver}
\label{sec:methodology}

\subsection{Problem Formulation}
\label{subsec:problem}
Our objective is to jointly learn a neural transceiver that can synthesize reliable waveforms adapted to diverse channel conditions. The neural transmitter $f_{\theta}^{\rm tx}$ and neural receiver $f_{\phi}^{\rm rx}$ are parameterized by  $\theta$ and $\phi$. To adaptively synthesize waveforms tailored to the current channel condition $\mathbf{s}$, we inject $\mathbf{s}$ into the transceiver where the transmitter is 
\begin{equation}
\tilde{\mathbf{x}}=f_{\theta}^{\rm tx}(\mathbf{c};\mathbf{s})
    \in\mathbb{C}^{N_x}.
    \label{eq:tx-map}
\end{equation}

Here, $\tilde{\mathbf{x}}$ is the raw unnormalized neural waveform, and $N_x$ is its time-domain sample budget. To ensure that the transmit waveform satisfies the available power budget, we normalize it by imposing an average-power constraint on the transmitted signal.$\mathbf{x} =
    \sqrt{{N_x}/{\|\tilde{\mathbf{x}}\|_2^2}}\,
    \tilde{\mathbf{x}}$
, where $\|\cdot\|_2$ is the Euclidean norm. 
The receiver with channel condition takes the full received waveform, including the channel tail, and produces
\begin{equation}
    \boldsymbol{\lambda}
    =f_{\phi}^{\rm rx}(\mathbf{y};\mathbf{s})
    \in\mathbb{R}^{N_b}.
    \label{eq:rx-map}
\end{equation}
The corresponding information-bit estimate is $\hat{\mathbf{b}}=f_{\rm dec}(\boldsymbol{\lambda})$. At the system level, the end-to-end objective is
\begin{equation}
    \min_{\theta,\phi}\;
    \operatorname{BER}\big(\mathbf{b},\hat{\mathbf{b}}\big).
    \label{eq:e2e-objective}
\end{equation}
Here, $\operatorname{BER}(\mathbf{b},\hat{\mathbf{b}})$ denotes the information-bit error rate, computed by averaging the blockwise error fraction $K^{-1}d_{\rm H}(\mathbf{b},\hat{\mathbf{b}})$ over all  blocks, where $d_{\rm H}(\cdot,\cdot)$ is the Hamming distance. 

Fig.~\ref{fig:overall_data_condition_flow} illustrates the end-to-end architecture of \sysname. Along the data path, the information bits are first encoded by the outer FEC encoder. The resulting coded bits are grouped into patches and mapped by the neural transmitter directly to a time-domain IQ waveform. After propagation through the wireless channel, the complete received waveform is embedded and processed by the neural receiver to produce coded-bit LLRs, which are then passed to the FEC decoder to recover the information bits. In parallel, separate TX and RX condition networks process the channel information available at each endpoint and modulate the corresponding neural layers. During training, the coded-bit BCE loss is backpropagated through the differentiable chain to jointly optimize all trainable components. During testing, the decoded information bits are compared with the original input bits to compute BER.

\subsection{Bit Embeddings and Condition Extraction}
\label{subsec:preparation}
To support long-sequence processing and effective channel conditioning, \sysname performs two key preprocessing steps before the neural transmitter and receiver. First, following the patch-based tokenization rationale of PatchTST~\cite{nie2023time}, neighboring coded bits are grouped into patches to shorten the content sequence. A shared MLP then lifts each multi-bit patch into a high-dimensional token that serves as an information unit for subsequent neural processing and feature modulation. Second, the raw channel condition is encoded into high-dimensional condition features, preparing it for injection into the latent representations of the TX and RX blocks. Together, the content tokens and condition features provide the two inputs required by the channel-conditioned transceiver.

\noindent$\blacksquare$ \textbf{Bit-Patch Tokenization.}
For the content representation, we divide the coded-bit vector into $N_{\rm tok}=N_b/P$ non-overlapping patches, each containing exactly $P$ consecutive coded bits. For $j=0,\ldots,N_{\rm tok}-1$, the $j$-th patch is
\begin{equation}
    \mathbf{c}^{(P)}_{j}
    =[c_{jP},\ldots,c_{jP+P-1}]^{\top}
    \in\{0,1\}^{P}.
    \label{eq:tx-patch}
\end{equation}
Thus, each patch is a $P$-dimensional binary vector that represents one unit of coded-bit information. A shared input MLP then lifts this vector into the $d$-dimensional latent space:
\begin{equation}
    \mathbf{t}^{\rm tx}_{0,j}
    =g_{\rm tx}^{\rm in}
      \left(\mathbf{c}^{(P)}_{j}
      -\tfrac{1}{2}\mathbf{1}_{P}\right)
    \in\mathbb{R}^{d}.
    \label{eq:tx-token}
\end{equation}

\begin{figure}[t!]
    \centering
    \includegraphics[width=\linewidth]{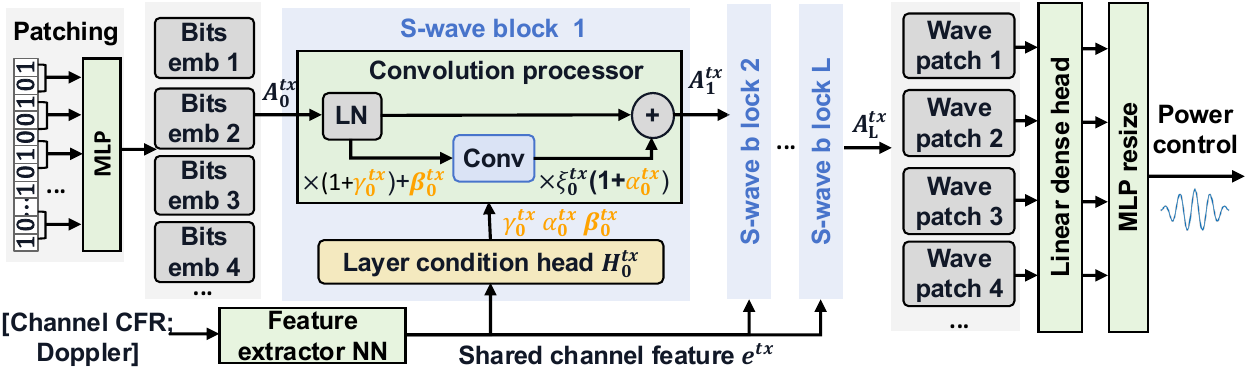}\vspace{-3mm}
 \caption{\textbf{\sysname neural transmitter.} Coded bits are patched and embedded before being processed by stacked temporal residual blocks. Channel-response and mobility features are injected into every block, as highlighted in yellow, to continuously adapt waveform synthesis. The resulting features are then mapped to IQ samples, resized, and power-normalized for transmission.}\vspace{-5mm}
 \label{fig:conditioned_tx}
\end{figure}

The same MLP mapping $g_{\rm tx}^{\rm in}:\mathbb{R}^{P}\rightarrow\mathbb{R}^{d}$ is reused for every patch. Consequently, each token $\mathbf{t}^{\rm tx}_{0,j}$ lifts corresponding coded-bit unit into a high-dimensional embedding space, enabling more effective interaction with the conditional features in the subsequent feature-mixing operations. Then the tokens are then stacked in their original patch order:
\begin{equation}
    \mathbf{A}^{\rm tx}_{0}
    =
    [\mathbf{t}^{\rm tx}_{0,0},\ldots,
    \mathbf{t}^{\rm tx}_{0,N_{\rm tok}-1}]^{\top}
    \in\mathbb{R}^{N_{\rm tok}\times d},
    \label{eq:tx-token-sequence}
\end{equation}
where the subscript $0$ indicates that $\mathbf{A}^{\rm tx}_{0}$ is the initial token sequence supplied to the first \sysname block shown in Fig.~\ref{fig:conditioned_tx}. This stacking operation transforms the bit sequence into a token-by-embedding representation, where the token dimension serves as the temporal axis and the embedding dimension is directly treated as the channel dimension. This representation naturally matches the input format of the subsequent 1D temporal convolutional backbone, thereby facilitating efficient feature mixing across tokens and embedding channels.

\noindent$\blacksquare$ \textbf{Channel-Condition Extraction.}
In parallel, to avoid repeated feature-extraction computations in every block during layer-wise condition injection, \sysname first projects the raw channel condition $\mathbf{s}$, includes CFR and mobility information, into a high-dimensional representation and shares the resulting condition embedding across all subsequent blocks. Let $\widehat{\mathbf{H}}\in\mathbb{C}^{N_H}$ denote the CFR, where $N_H$ is the number of represented frequency-domain coefficients, and let $v$ denote the mobility information. Generic preprocessing operators $\mathcal{P}_h$ and $\mathcal{P}_v$ map these inputs to real-valued feature vectors in $\mathbb{R}^{d_h}$ and $\mathbb{R}^{d_v}$, respectively. These operators place the heterogeneous CFR and mobility inputs on comparable numerical scales, preventing either input from dominating the condition extractor solely because of its raw magnitude. At each endpoint, we concatenate their outputs to form the local condition vector
\begin{equation}
    \mathbf{s}=
    \left[
    \mathcal{P}_h(\widehat{\mathbf{H}})^{\top},
    \mathcal{P}_v(v)^{\top}
    \right]^{\top}
    \in\mathbb{R}^{d_h+d_v}.
    \label{eq:condition-vector}
\end{equation}
The channel-condition vector is then processed by separate TX and RX condition extractors $g_{\rm cond}^{u}$, where $u\in\{\mathrm{tx},\mathrm{rx}\}$:
\begin{equation}
    \mathbf{e}^{u}=g_{\rm cond}^{u}(\mathbf{s}),
    \qquad \mathbf{e}^{u}\in\mathbb{R}^{d_e}.
    \label{eq:condition-embedding}
\end{equation}
Both endpoints use the same format for $\mathbf{s}$ in~\eqref{eq:condition-embedding}. The transmitter uses the latest feedback, whereas the receiver can use a more recent CFR estimate. 
\subsection{Channel-Conditioned Neural Transmitter}
\label{subsec:tx}

This subsection presents the core waveform transmitter of \sysname, which comprises three main components, as shown in Fig.~\ref{fig:conditioned_tx}. First, the temporal residual backbone processes the embedded bit-patch token sequence, captures its temporal structure, and mixes the content with injected channel features to form a waveform-bearing representation. Second, layer-wise condition injection converts the extracted channel features into block-specific controls that adapt the computation of every residual block. Finally, the IQ projection and learned waveform resize convert the resulting token sequence into I/Q samples of the required length, followed by power normalization to produce the transmitted waveform.

\noindent$\blacksquare$ \textbf{Temporal Residual Backbone.}
We use $\mathbf{A}^{\rm tx}_{\ell}$ to denote the input to block $\ell$. Its sequence axis follows the ordered bit-patch tokens, while its $d$ channels form the latent embedding dimension. As shown in Fig.~\ref{fig:conditioned_tx}, the temporal backbone consists of $L$ repeated \sysname blocks. Within block $\ell$, the blue Conv module $C_{\ell}^{\rm tx}$ mixes neighboring token embeddings and expands the temporal receptive field while preserving the shape $N_{\rm tok}\times d$. Its transformed features return through the residual path to produce $\mathbf{A}^{\rm tx}_{\ell+1}$, and cascading all $L$ blocks yields the final representation $\mathbf{A}^{\rm tx}_{L}$. Around each Conv module, block-specific controls derived from the high-dimensional channel feature modulate the latent content before and after convolution, thereby mixing the bit-patch information with the channel condition throughout the backbone. The following part details this layer-wise condition injection.

\label{subsec:condition_injection}
\label{subsec:adaln}
\noindent$\blacksquare$ \textbf{Layer-Wise Condition Injection.}
For layer-wise condition injection, \sysname uses $\mathbf{e}^{\rm tx}$ from \eqref{eq:condition-embedding} as the high-dimensional TX-side channel feature shared by all transmitter blocks. Following feature-wise modulation~\cite{perez2018film} and adaptive normalization~\cite{peebles2023scalable}, each block $\ell$ employs an independent linear head to translate this shared feature into three block-specific, $d$-dimensional control vectors:
\begin{equation}
    H^{\rm tx}_{\ell}(\mathbf{e}^{\rm tx})
    =
    \left[
    (\boldsymbol{\gamma}^{\rm tx}_{\ell})^{\top},
    (\boldsymbol{\beta}^{\rm tx}_{\ell})^{\top},
    (\boldsymbol{\alpha}^{\rm tx}_{\ell})^{\top}
    \right]^{\top}
    \in\mathbb{R}^{3d},
    \label{eq:tx-condition-head}
\end{equation}
where $\boldsymbol{\gamma}_{\ell}^{\rm tx}$ scales normalized features, $\boldsymbol{\beta}_{\ell}^{\rm tx}$ shifts them, and $\boldsymbol{\alpha}_{\ell}^{\rm tx}$ gates the transformed residual.

The first two controls form the conditioned block input
\begin{equation}
    \widetilde{\mathbf{A}}^{\rm tx}_{\ell}
    =
    \left(\mathbf{1}+\boldsymbol{\gamma}^{\rm tx}_{\ell}\right)
    \odot {\rm LN}(\mathbf{A}^{\rm tx}_{\ell})
    +\boldsymbol{\beta}^{\rm tx}_{\ell}.
    \label{eq:conditioned-stage-input}
\end{equation}
Here, ${\rm LN}(\cdot)$ denotes layer normalization over the $d$ feature channels of each token, and $\odot$ denotes element-wise multiplication, with the $d$-dimensional control vectors broadcast along the token axis.
The block then performs temporal mixing and a gated residual update:
\begin{equation}
    \mathbf{Z}^{\rm tx}_{\ell}
    =C_{\ell}^{\rm tx}(\widetilde{\mathbf{A}}^{\rm tx}_{\ell}),
    \mathbf{A}^{\rm tx}_{\ell+1}
    =
    \mathbf{A}^{\rm tx}_{\ell}
    +
    \boldsymbol{\xi}^{\rm tx}_{\ell}
    \odot
    \left(\mathbf{1}+\boldsymbol{\alpha}^{\rm tx}_{\ell}\right)
    \odot\mathbf{Z}^{\rm tx}_{\ell}
    \label{eq:conditioned-stage-residual}
\end{equation}
where $\boldsymbol{\xi}^{\rm tx}_{\ell}\in\mathbb{R}^{d}$ is a learned layer scale. Thus, $\boldsymbol{\gamma}$ and $\boldsymbol{\beta}$ select an affine feature representation before temporal convolution, whereas $\boldsymbol{\alpha}$ controls how strongly the channel-specific transformation changes the identity path. Together, the feature-wise affine transformation and residual gating provide a lightweight mechanism for mixing the channel condition with the content representation. By reshaping the distribution of high-dimensional latent features in every block, this mechanism enables a shared backbone to synthesize channel-dependent waveforms efficiently.

\noindent$\blacksquare$ \textbf{IQ Projection and Waveform Resize.}
After all $L$ blocks, $\mathbf{A}^{\rm tx}_{L}$ is the high-dimensional channel-conditioned sequence. The remaining output stage no longer performs condition injection; it converts this token representation into the required waveform geometry. A learnable linear dense layer $h_{\rm IQ}:\mathbb{R}^{d}\rightarrow\mathbb{R}^{2}$ is applied independently to every token, producing $\mathbf{R}^{\rm tx}=h_{\rm IQ}(\mathbf{A}^{\rm tx}_{L})\in\mathbb{R}^{N_{\rm tok}\times2}$, whose two feature channels represent I and Q. Because the token count differs from the target waveform length, the transmitter resizes the sequence residually: linear interpolation provides the base and an MLP learns the correction:
\begin{equation}
    \widetilde{\mathbf{R}}^{\rm tx}
    =
    \mathcal{B}_{N_{\rm tok}\rightarrow N_x}(\mathbf{R}^{\rm tx})
    +\left[g_{\omega_{\rm tx}}\!\left((\mathbf{R}^{\rm tx})^{\top}\right)\right]^{\top}.
    \label{eq:learned-resize}
\end{equation}
Here, $\mathcal{B}_{N_{\rm tok}\rightarrow N_x}$ is the fixed linear-interpolation branch, and the feature-channel-shared time-axis MLP $g_{\omega_{\rm tx}}$ is the learned residual branch. Their sum yields the unnormalized IQ representation $\widetilde{\mathbf{R}}^{\rm tx}\in\mathbb{R}^{N_x\times2}$. Its two columns serve as the in-phase and quadrature components and are combined into the complex waveform $\tilde{\mathbf{x}}\in\mathbb{C}^{N_x}$. The waveform is then power-normalized as $\mathbf{x}=\sqrt{N_x/\|\tilde{\mathbf{x}}\|_2^2}\,\tilde{\mathbf{x}}$ and transmitted directly. Thus, the transmitter maps the encoded bits directly to time-domain IQ samples.

\subsection{Neural Waveform Receiver}
\label{subsec:rx}
\begin{figure}[t!]
    \centering
    \includegraphics[width=\linewidth]{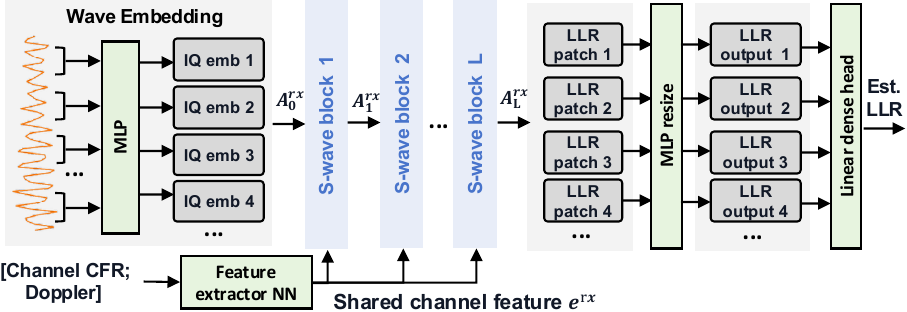}
\vspace{-5mm}
 \caption{\textbf{\sysname neural receiver.} Real and imaginary samples, including the channel delay tail, are embedded and processed by the same scale--shift--gate residual design used at the transmitter. The learned RX MLP resize first maps the high-dimensional hidden sequence to the coded-bit token length, and a linear head then produces $P$ LLRs per token.}\vspace{-5mm}
\label{fig:conditioned_rx}
\end{figure}

The receiver adopts the same principle for constructing and modulating hidden representations, but solves the inverse problem. As illustrated in Fig.~\ref{fig:conditioned_rx}, it embeds the complete received waveform, and processes the resulting sequence with the \sysname blocks stack. The RX condition extractor supplies the shared feature used by all block-specific heads. Its output mapping mirrors the transmitter in reverse order. 
Specifically, each received sample is lifted according to
\begin{equation}
    \mathbf{a}^{\rm rx}_{0,t}
    =g_{\rm rx}^{\rm in}
    \left([\Re\{y_t\},\Im\{y_t\}]^{\top}\right),
    \label{eq:rx-embedding}
\end{equation}
where $t=0,\ldots,N_y-1$ and $g_{\rm rx}^{\rm in}$ is the receiver input MLP. Stacking these sample embeddings in temporal order gives $\mathbf{A}^{\rm rx}_{0}=[\mathbf{a}^{\rm rx}_{0,0},\ldots,\mathbf{a}^{\rm rx}_{0,N_y-1}]^{\top}\in\mathbb{R}^{N_y\times d}$, which is supplied to the first receiver block. Once these waveform tokens are formed, each receiver block uses an independent condition head to transform $\mathbf{e}^{\rm rx}$ into its scale, shift, and residual-gate vectors. It follows \eqref{eq:tx-condition-head}--\eqref{eq:conditioned-stage-residual} after replacing every transmitter superscript by $\mathrm{rx}$.

After the residual stack, the receiver first applies the analogous residual resize with independent parameters to align the sequence length while preserving all $d$ hidden feature channels:
\begin{equation}
    \overline{\mathbf{A}}^{\rm rx}
    =
    \mathcal{B}_{N_y\rightarrow N_{\rm tok}}(\mathbf{A}^{\rm rx}_{L})
    +\left[g_{\omega_{\rm rx}}\!\left((\mathbf{A}^{\rm rx}_{L})^{\top}\right)\right]^{\top}
    \in\mathbb{R}^{N_{\rm tok}\times d}.
    \label{eq:rx-learned-resize}
\end{equation}
This operation maps $N_y$ received-sample embeddings to $N_{\rm tok}$ coded-bit tokens without compressing their latent features. A learnable $P$-output linear dense layer is then applied independently to every resized token to project its $d$ features into coded-bit LLRs,
\begin{equation}
    \boldsymbol{\lambda}
    =\operatorname{vec}\!\left(
        h_{\rm LLR}(\overline{\mathbf{A}}^{\rm rx})
    \right)
    \in\mathbb{R}^{N_b}.
    \label{eq:rx-llr-head}
\end{equation}
The receiver therefore learns the paired full-waveform-to-LLR mapping under the end-to-end loss.

\subsection{Training and Loss}
\label{subsec:training}

To mitigate the effects of channel aging and rapid channel variations, we train \sysname to rely less on precise CFR estimates when synthesizing and decoding waveforms. During training, the condition vector $\mathbf{s}$ at both endpoints contains CFR values sampled at only two instants per frame. Channel gain and phase can vary substantially between these observations. Under this uncertainty, end-to-end training encourages the transmitter to embed a reference signal, or \emph{implicit pilot}, in the waveform. The receiver can use this reference to track those variations and recover the transmitted bits.

Following prior work~\cite{ait2022waveform}, we train \sysname end to end using coded-bit binary cross-entropy (BCE) as a differentiable surrogate for the BER objective in~\eqref{eq:e2e-objective}. To encourage generalization, we sample different channels, delay spreads, user speeds, information bit sequences, and AWGN levels across mini-batches of $B_{\rm tr}$ frames. The Monte Carlo loss estimate is
\begin{equation}
    \widehat{\mathcal{L}}_{\rm BCE}
    =\frac{1}{B_{\rm tr}N_b}
    \sum_{m=1}^{B_{\rm tr}}\sum_{i=0}^{N_b-1}
    \operatorname{BCE}\!\left(c_i^{(m)},\lambda_i^{(m)}\right).
    \label{eq:bce}
\end{equation}
In frame $m$, $c_i^{(m)}$ denotes the $i$-th coded bit and $\lambda_i^{(m)}$ its predicted LLR. The sigmoid maps $\lambda$ to the estimated probability $p=\sigma(\lambda)$ that $c=1$, giving $\operatorname{BCE}(c,\lambda)=-c\log p-(1-c)\log(1-p)$.

\subsection{Deployment and Protocol}
\label{subsec:channel_state_assumption}

\begin{figure}[t!]
    \centering
    \includegraphics[width=\linewidth]{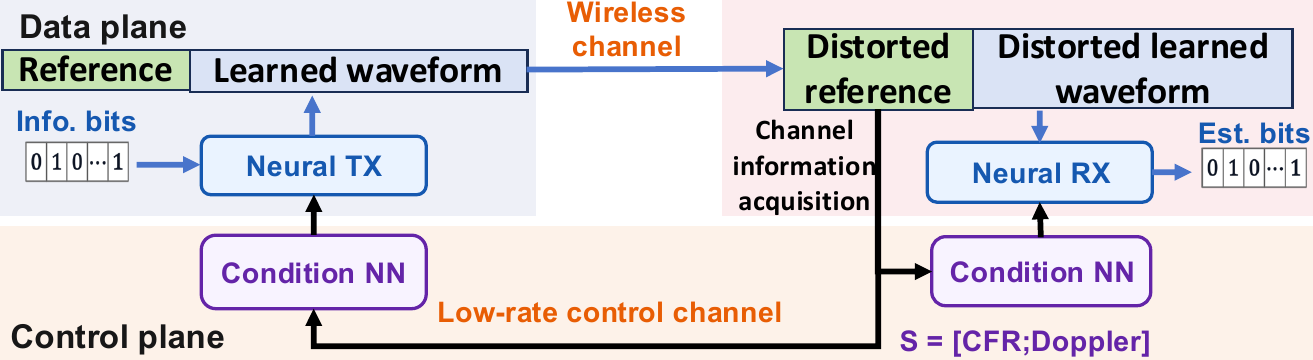}\vspace{-2mm}
    \caption{\textbf{Deployment of \sysname.}
    The data plane carries a synchronization preamble and a learned payload. The receiver feeds back channel updates over the control plane. Both endpoints can reuse a condition estimate while the channel remains stable.}\vspace{-3mm}
    \label{fig:deployment_protocol}
\end{figure}
The conditioning networks in \sysname accept CFR estimates in the format of~\eqref{eq:condition-vector}, regardless of how the receiver obtains them. In Fig.~\ref{fig:deployment_protocol}, the receiver can estimate the CFR from OFDM pilots, a Zadoff--Chu (ZC) preamble, or another reference signal that covers the required frequencies and times. When the channel varies little over a burst, one preamble estimate can suffice for the entire payload. Faster variations require additional observations or channel prediction.

At initialization or when the channel changes, the receiver feeds back the updated condition $\widehat{\mathbf{s}}$ and an activation block index. The transmitter uses the latest available feedback, while the receiver can use a more recent local estimate. During a stable interval, both endpoints can reuse the same condition across blocks, amortizing feedback overhead. Mobility information can come from positioning or inertial sensors, or from the temporal correlation of successive CFR estimates.

\section{Experiments}
\label{sec:experiments}

We compare \sysname and the baselines on statistical and ray-traced channels, accounting for the delay between channel estimation and transmission. We then evaluate \sysname on measured indoor channels, assess the peak-to-average power ratio (PAPR) and adjacent channel leakage ratio (ACLR) in simulation, and transmit data frames over the air using USRP radios.

\subsection{Experimental Setup and Baselines}
\label{subsec:exp_settings}
All NN components are implemented in TensorFlow~2.18, while the communication system and channel simulations are built using Nvidia Sionna~1.2.1.

\textbf{Reference OFDM Frame}: To align with a common transmission budget, we use a reference frame comprising 14 OFDM symbols, with 32 subcarriers per symbol and a subcarrier spacing of 15~kHz. All data subcarriers use QPSK modulation. OFDM symbol indices 2 and 11 are reserved for pilots, while the remaining 12 symbols carry data encoded by a rate-$1/2$ LDPC code. Each OFDM symbol is converted by a 32-point IFFT and prepended with a three-sample CP. The resulting frame carries 384 information bits, produces 768 coded bits, and occupies 490 complex baseband samples.

\textbf{\sysname Input and Output}: The coded-bit and transmit-sample budgets match those of the reference OFDM frame. After channel propagation, all methods retain the same 508-sample received observation. (1)~\textit{Transmitter.} \sysname takes 768 coded bits and the channel condition as inputs and outputs 490 time-domain baseband IQ samples. (2)~\textit{Receiver.} \sysname combines its own channel estimate and the user speed with 508 received IQ samples and outputs 768 coded-bit LLRs. The received observation consists of the channel output corresponding to the 490-sample transmitted waveform and an 18-sample delay tail, which preserves delayed energy up to the maximum channel-induced delay considered in our setup. (3)~\textit{Channel condition.} In the BER simulations, each endpoint uses two 32-bin estimated CFR snapshots aligned with OFDM symbol indices 2 and 11 and the user speed. Specifically, $\mathcal{P}_h$ flattens and concatenates the real and imaginary components of the CFR snapshots, while $\mathcal{P}_v(v)=\log_{10}(1+v)$ compresses the numerical range of the speed. Their outputs instantiate the channel condition $\mathbf{s}$ in \eqref{eq:condition-vector}.

\textbf{NN Architecture}: We set the bit-patch size to $P=2$. The TX patch embedder and RX sample embedder are two-layer MLPs with a 1024-unit hidden layer and a 256-dimensional output. Both endpoints then employ eight one-dimensional temporal residual blocks with a fixed input and output width of $d=256$. Within each block, a pointwise projection expands the features to 512 channels, a depthwise convolution with kernel size 5 performs temporal mixing, and a second pointwise projection returns them to 256 channels. The dilation factors of the eight blocks are $\{1,2,4,8,16,32,64,128\}$. Separate TX and RX condition extractors each use two 512-unit hidden layers followed by a 512-dimensional mixing layer. For every residual block, an independent linear condition head maps this feature to the three 256-dimensional controls used for feature scaling, shifting, and residual gating. The TX IQ head and RX LLR head are single linear dense layers. Each learned sequence-resize module contains two 1024-unit hidden layers followed by a length-matching output layer and provides a residual correction to linear interpolation.

\textbf{Channel}: We consider a SISO link with one transmit antenna and one receive antenna operating at 3.5~GHz. During training, the channel configuration spans RMS delay spreads of $[0.5,3]\,\mu{\rm s}$, speeds of $[0,150]\,{\rm m/s}$, and $E_b/N_0$ values of $[0,15]$~dB. We model propagation using all five Clustered Delay Line (CDL) profiles standardized in 3GPP TR~38.901 and implemented through Sionna's CDL module. A CDL model represents a time-varying, frequency-selective multipath channel as clusters of propagation paths with profile-specific normalized delays, powers, and departure/arrival angles. CDL-A, CDL-B, and CDL-C represent three distinct NLOS profiles, whereas CDL-D and CDL-E are LOS profiles containing a dominant specular component. These profiles do not impose a fixed delay spread; Sionna scales their normalized delays to the requested RMS delay spread. Unless stated otherwise, the evaluation uses CDL-C with an RMS delay spread of $1\,\mu{\rm s}$, $E_b/N_0\in[-2,12]$~dB in 2-dB steps, and speeds of $\{0,25,30,50,75,100\}\,{\rm m/s}$.

\textbf{Training.} We draw the CDL profile and speed uniformly and the RMS delay spread log-uniformly. We sample $E_b/N_0$ uniformly for each frame. Both endpoints use the current simulated channel during training. We train \sysname for 60,000 Adam steps with a batch size of 16, a learning rate of $2\times10^{-4}$, and a global gradient norm limit of 1.

\textbf{Baselines.} We compare \sysname with three baseline families.
(1)~\emph{OFDM} uses pilot-aided LS channel estimation, linear interpolation, and one-tap LMMSE equalization per resource element~\cite{o2017introduction}.
(2)~\emph{Orthogonal Time Frequency Space (OTFS)}~\cite{hadani2017orthogonal} estimates the channel from an embedded delay-Doppler pilot.
(3)~We evaluate two variants of DeepOFDM~\cite{ankireddy2025deepofdm}. In \emph{DeepOFDM}, the transmitter concatenates the estimated CFR with its input features. In \emph{DeepOFDM (no CSI)}, the transmitter receives no channel information.

\textbf{Setup.} For a fair comparison, we use the same LS estimator and pilot pattern for \sysname and OFDM in simulation. \sysname can use any estimator that provides the required CFR samples, including one based on a ZC preamble. At each $E_b/N_0$, both methods use the same pilot power and noise variance on all 32 subcarriers at symbol indices 2 and 11. OFDM uses in-frame pilots. Each \sysname endpoint uses a separate OFDM reference frame with independent noise and receives the simulated speed. We report post-LDPC information-bit BER. The 490-sample data frame budget excludes sounding and feedback airtime and energy.

\textbf{Channel aging.} To evaluate the impact of channel aging in simulation, we model the channel variation between feedback acquisition and data transmission. Let $\mathbf{H}=\mathbf{H}_{\rm LoS}+\mathbf{H}_{\rm s}$ denote the current channel. We generate the pilot observations used for transmitter feedback through a correlated channel
\begin{equation}
    \mathbf{H}_{\rm fb}=\mathbf{H}_{\rm LoS}
    +\alpha\mathbf{H}_{\rm s}+\sqrt{1-\alpha^2}\,\mathbf{W},
    \label{eq:aging}
\end{equation}
where $\mathbf{W}$ is an independent copy of the scattered component $\mathbf{H}_{\rm s}$. The coefficient $\alpha\in[0,1]$ controls the correlation between the scattered components of $\mathbf{H}$ and $\mathbf{H}_{\rm fb}$ while preserving their average power. Smaller values of $\alpha$ indicate more severe channel aging.

\begin{figure}[!t]
    \centering
    \vspace{0pt}
    \centering
    \includegraphics[width=\linewidth]{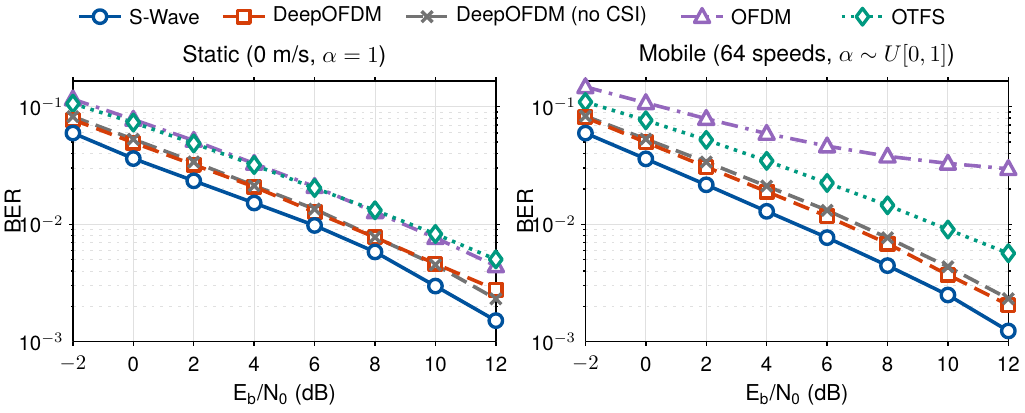}
    \vspace{-8mm}
    \caption{BER on CDL-C with fresh (left) and aged (right) feedback.}\vspace{-6mm}
    \label{fig:est_chn}
\end{figure}

\begin{figure*}[!t]
    \centering
    \def\pairedPlotHeight{77.75bp}
    \begin{minipage}[t]{0.735\textwidth}
        \centering
        \includegraphics[height=\pairedPlotHeight]{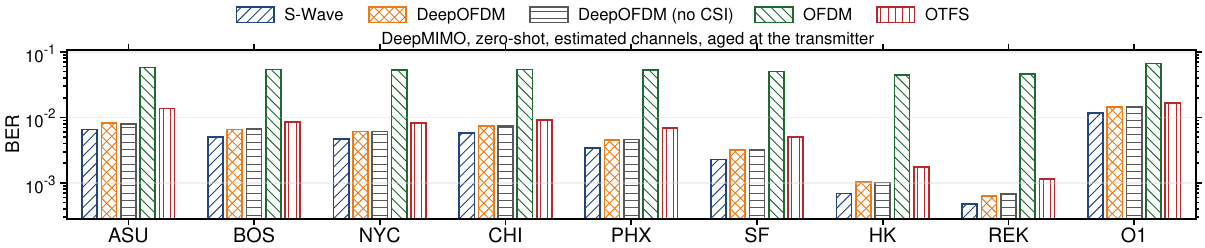}\vspace{-3mm}
        \caption{BER in nine unseen DeepMIMO scenarios with a $1.02$~ms feedback delay.}
        \label{fig:baseline_est_all}
    \end{minipage}
    \hspace{0.008\textwidth}
    \begin{minipage}[t]{0.235\textwidth}
        \centering
        \includegraphics[height=\pairedPlotHeight]{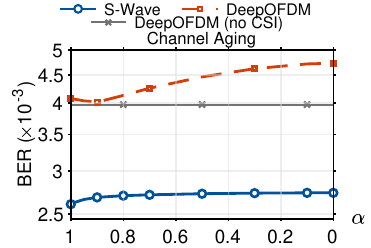}\vspace{-3mm}
        \caption{BER vs. $\alpha$ at 10~dB.}\vspace{-3mm}
        \label{fig:exp_aging}
    \end{minipage}
    \vspace{-5.5mm}
\end{figure*}
\vspace{-3mm}
\subsection{Effectiveness and Robustness Evaluation}

\noindent\textbf{Statistical Channel.}
We evaluate \sysname on static and mobile links under CDL-C, a statistical channel model used in training. For static links ($0$~m/s), we use current CFR estimates ($\alpha=1$) and simulate at least 4,096 frames per $E_b/N_0$ point. For mobile links, we sample 64 speeds uniformly from $[0,100]$~m/s. At each speed, we simulate 256 links and draw $\alpha$ independently and uniformly from $[0,1]$ for each link. As shown in Fig.~\ref{fig:est_chn}, \sysname achieves the lowest BER at all eight $E_b/N_0$ points in both settings. Relative to DeepOFDM, the strongest baseline on average, \sysname reduces mean BER by $25.7\%$ on static links and $28.7\%$ on mobile links. At high speeds, linear interpolation of channel estimates from OFDM's two pilot symbols per frame can miss rapid channel variations, leaving residual distortion after one-tap equalization. This may explain why OFDM and OTFS achieve similar BERs on static links but OFDM incurs a larger BER increase on mobile links. \sysname jointly learns to map coded bits to time-domain samples and received samples to bit LLRs. Conditioning both mappings on CFR estimates and user speed helps \sysname account for mobility-induced distortion and may reduce mismatches between waveform synthesis and detection.

\noindent\textbf{Ray Tracing Scenarios.} To assess robustness, we evaluate \sysname and all baselines on nine unseen ray-traced DeepMIMO scenarios without fine-tuning any neural model. We introduce a $1.02$~ms feedback delay to model channel aging. For each scenario, we average BER over eight $E_b/N_0$ values and six user speeds of $\{0,3,10,25,50,100\}$~m/s. As shown in Fig.~\ref{fig:baseline_est_all}, \sysname achieves the lowest mean BER in every scenario. Its overall mean BER is $4.485\times10^{-3}$, $22.1\%$ lower than DeepOFDM's $5.757\times10^{-3}$. OFDM and OTFS achieve mean BERs of $5.326\times10^{-2}$ and $7.916\times10^{-3}$, respectively. These results show that \sysname generalizes from statistical CDL channels to unseen ray-traced environments and retains its BER advantage under delayed feedback.

\begin{figure}[t!]
    \centering
    \includegraphics[width=0.85\linewidth]{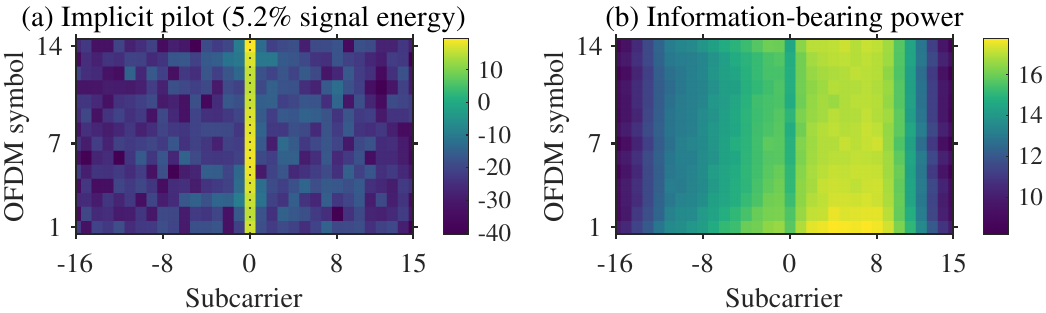}\vspace{-4mm}
    \caption{Coherent implicit pilot power and information-bearing power.}\vspace{-5mm}
    \label{fig:tx_waveform_channel_modes}
\end{figure}

\noindent\textbf{Impact of Channel Aging.} We vary $\alpha$ in~\eqref{eq:aging} on CDL-C at $E_b/N_0=10$~dB. Fig.~\ref{fig:exp_aging} shows that \sysname is more robust to channel aging than CSI-conditioned DeepOFDM. As $\alpha$ decreases from 1 to 0, mean BER across the six speeds rises by $4.9\%$ for \sysname (from $2.606\times10^{-3}$ to $2.734\times10^{-3}$) and by $16.3\%$ for DeepOFDM (from $4.066\times10^{-3}$ to $4.728\times10^{-3}$). This robustness may stem from the receiver's ability to combine the learned implicit pilot (Fig.~\ref{fig:tx_waveform_channel_modes}(a)) with its own CFR estimate for the current frame (Fig.~\ref{fig:deployment_protocol}) during decoding.

\vspace{-3mm}
\subsection{Evaluation on Measured Channels and OTA Transmission}

\begin{figure}[!t]
    \centering
    \vspace*{0.5mm}
    \includegraphics[width=0.61538\linewidth]{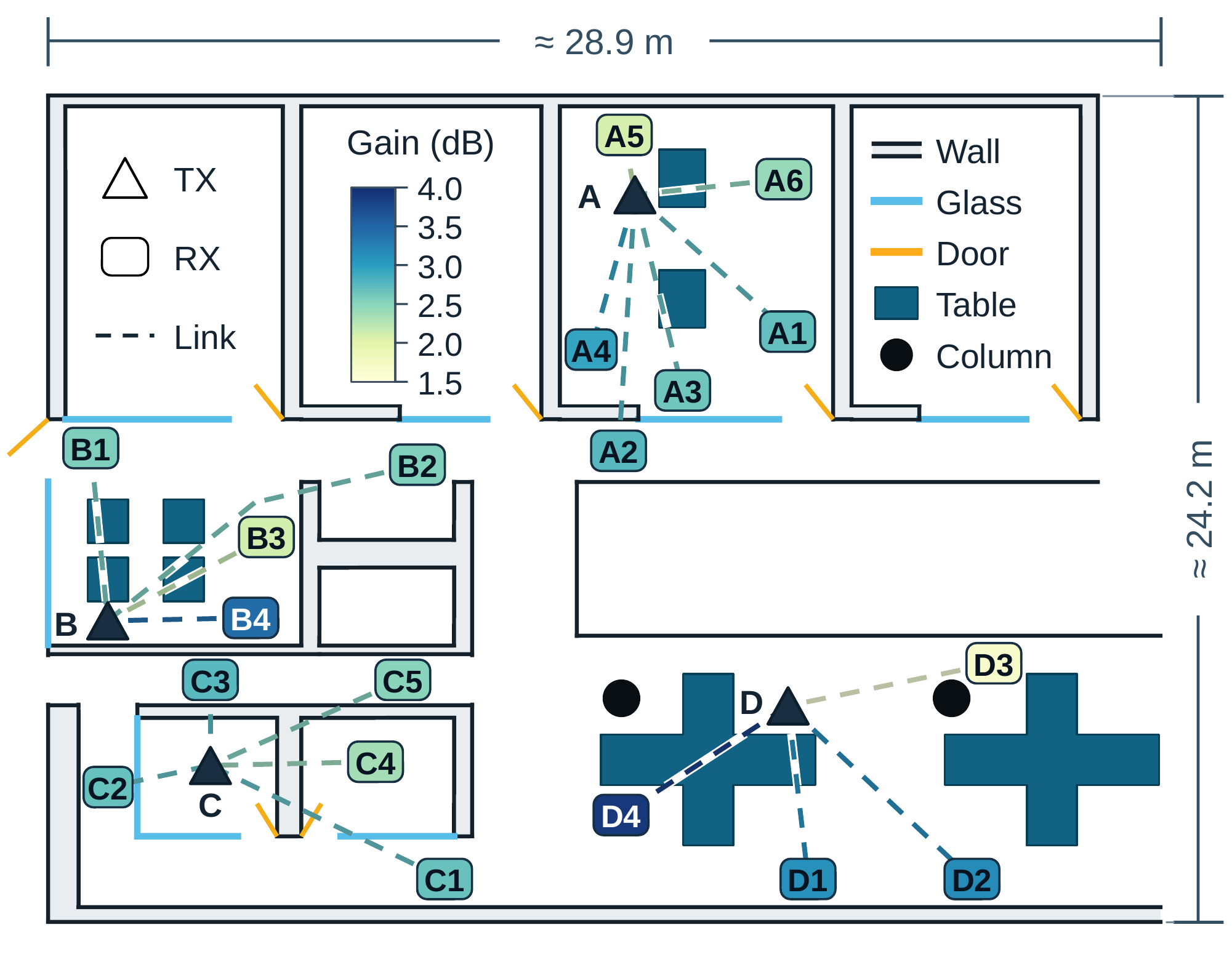}%
    \includegraphics[width=0.38461\linewidth]{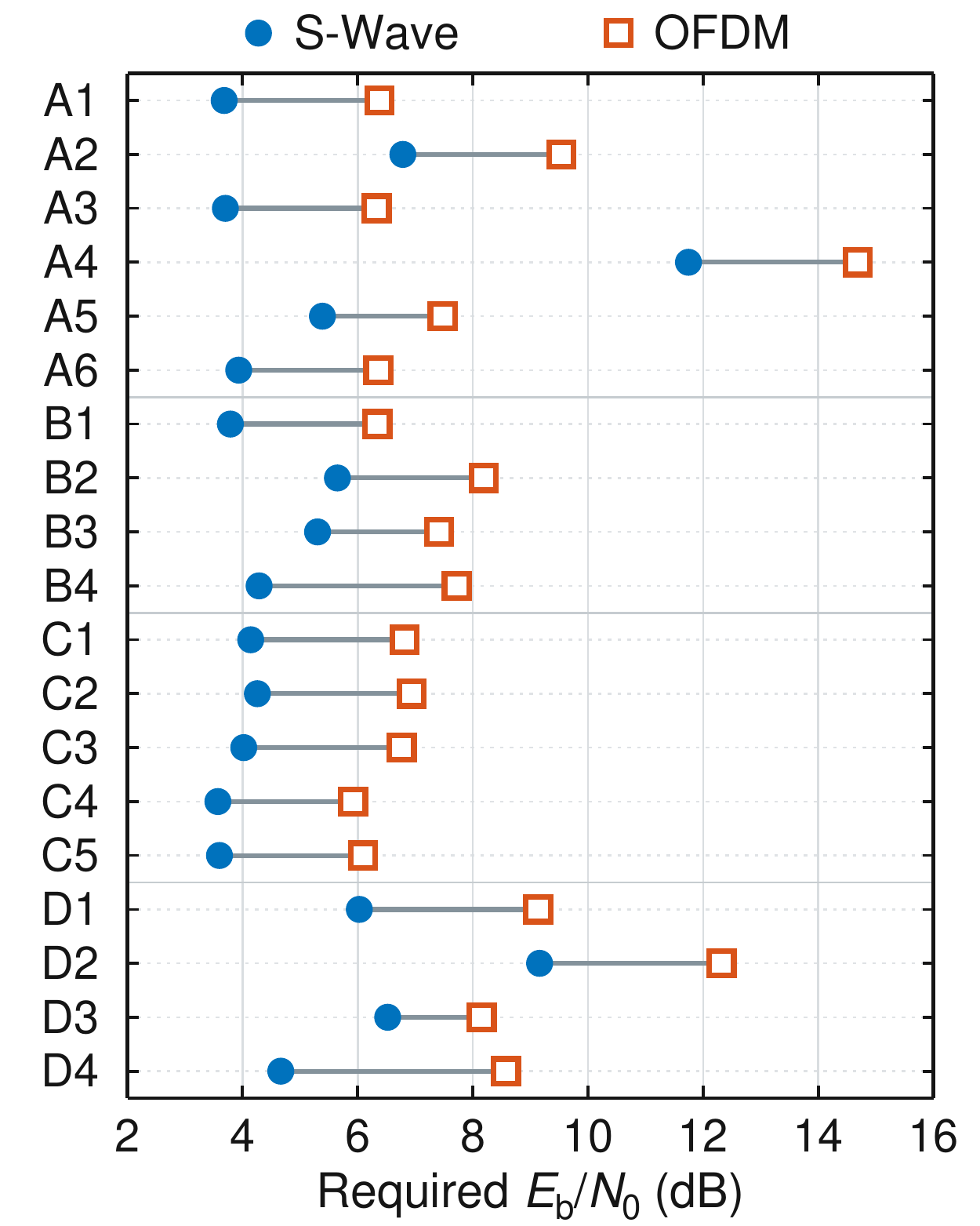}\vspace{-2mm}
    \caption{Indoor links (schematic) and required $E_b/N_0$ at BER $10^{-3}$. Receiver colors show the gain of \sysname over OFDM.}
    \label{fig:system_deployment}
\end{figure}

\noindent\textbf{Evaluation on Measured Channels.}
We use USRP radios and ZC sounding sequences to measure 19 indoor links at 3.5~GHz across four transmitter sites (Fig.~\ref{fig:system_deployment}). We collect 1,000 channel impulse responses per link at 100~ms intervals, normalize each trace to a common average power, and use it for offline evaluation. We estimate the required $E_b/N_0$ at a target BER of $10^{-3}$ through interpolation. Without calibration, \sysname requires a lower $E_b/N_0$ than OFDM on every unseen link, with a $2.73$~dB gain ($7.36$ vs.\ $10.09$~dB) at a mean BER of $10^{-3}$ across links.

\begin{figure}[!t]\vspace{-3mm}
    \centering
    \begin{minipage}[b]{0.48\linewidth}
        \centering
        \includegraphics[width=\linewidth]{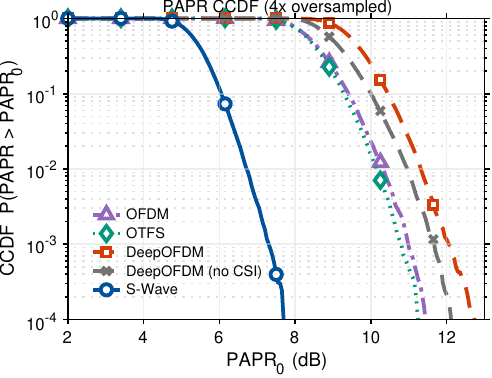}\vspace{-3mm}
        \caption{PAPR.}\vspace{-5mm}
        \label{fig:exp_papr}
    \end{minipage}
    \hfill
    \begin{minipage}[b]{0.48\linewidth}
        \centering
        \includegraphics[width=\linewidth]{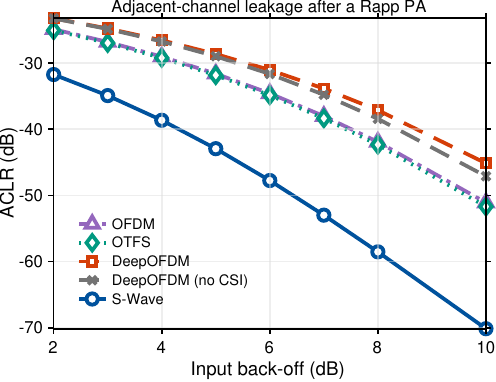}\vspace{-3mm}
        \caption{ACLR.}\vspace{-5mm}
        \label{fig:exp_aclr}
    \end{minipage}
\end{figure}

\noindent\textbf{PAPR and ACLR.} Two key metrics for hardware deployment are PAPR, the ratio of peak to average power, and ACLR, defined here as adjacent-channel power divided by in-band power after amplification. Since the measured-channel evaluation does not model the power amplifier, we simulate its nonlinear response before the OTA tests. We use static CDL-C links at $E_b/N_0=10$~dB with $4\times$ oversampling and the current simulated CFR at the \sysname transmitter. Without explicit PAPR regularization, \sysname achieves a mean PAPR of $5.41$~dB, $4.19$~dB below DeepOFDM (Fig.~\ref{fig:exp_papr}). With a Rapp amplifier ($p=3$) at $6$~dB input back-off, \sysname achieves an average ACLR of $-47.76$~dB across both adjacent channels, $16.71$~dB below DeepOFDM (Fig.~\ref{fig:exp_aclr}). These results suggest that \sysname can reduce amplifier headroom requirements while limiting interference to neighboring channels.

\begin{figure}[!t]
    \centering
    \includegraphics[width=0.466\linewidth]{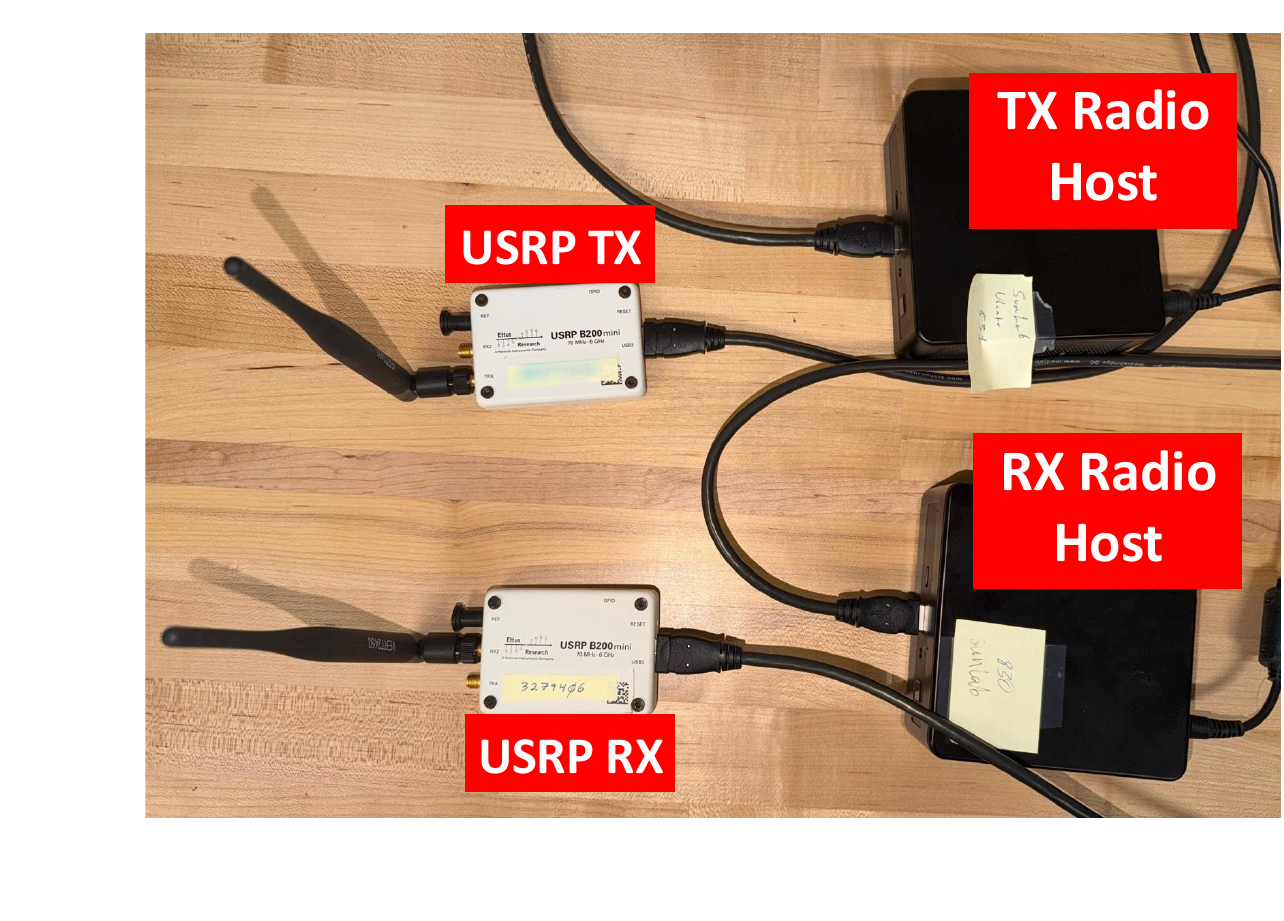}\hfill
    \includegraphics[width=0.505\linewidth]{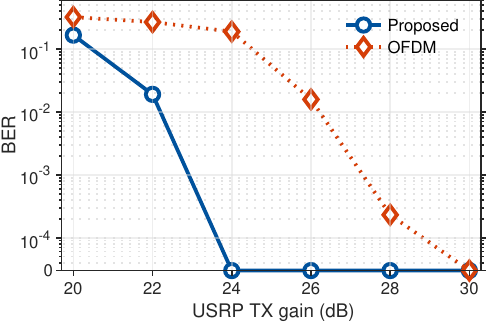}\vspace{-5mm}
    \caption{USRP testbed (left) and OTA BER versus USRP transmit gain (right). The blue curve shows \sysname. Zero denotes no observed bit errors.}\vspace{-5mm}
    \label{fig:usrp_ota_deployment}
\end{figure}

\begingroup\clubpenalty=10000
\noindent\textbf{Over-the-Air Evaluation.}
To validate the practical feasibility of \sysname beyond simulation, we implement and evaluate it on a real over-the-air testbed. Fig.~\ref{fig:usrp_ota_deployment} (left) shows the radio-side deployment. Two independently clocked USRP B200mini radios connect over USB to dedicated TX and RX radio hosts, which handle UHD control and real-time IQ streaming. The neural transmitter and receiver execute on a separate GPU-equipped edge server that exchanges IQ samples and control messages with the two radio hosts. This server is not shown in the photograph. The radios operate at 3.5~GHz with a sampling rate of 480~ksample/s. \sysname and OFDM use the same physical frame, comprising a shared ZC preamble, a method-specific information-bearing payload, a guard interval, and a zero tail. The ZC preamble supports synchronization, carrier-frequency-offset correction, and channel estimation. Both methods use identical preamble, guard, zero-tail, and payload-length budgets. Only the payload-generation method differs. At the receiver, the neural decoder retains the complete payload together with its channel-induced delay tail.
\par\endgroup

The ZC preamble also provides an LS channel estimate, which is converted into CFR snapshots with the same format as those used in simulation and supplied to \sysname as its channel condition. For a fair comparison, OFDM uses the same ZC-assisted estimate and combines it with its in-frame pilot estimate. Condition updating and feedback follow the protocol in Sec.~\ref{subsec:channel_state_assumption}. As shown in Fig.~\ref{fig:usrp_ota_deployment} (right), \sysname consistently outperforms OFDM at TX gains from 20 to 28~dB and remains effective under oscillator offset, RF impairments, and measured propagation.

\begin{figure}[t!]
    \centering
    \includegraphics[width=0.95\linewidth]{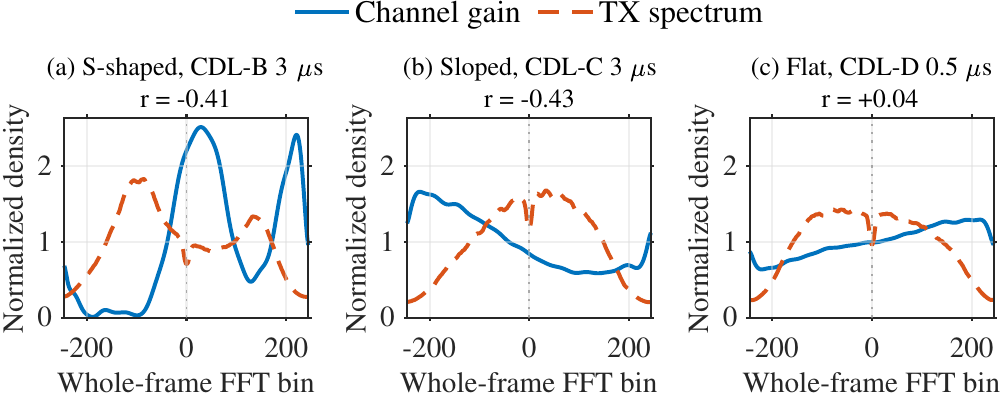}\vspace{-4mm}
    \caption{{Normalized channel response and synthesized TX spectrum}.}\vspace{-7mm}
\label{fig:tx_waveform_spectrum}
\end{figure}
\vspace{-2mm}
\subsection{Learned-Waveform Analysis}
\noindent$\blacksquare$ \textbf{Implicit Pilot-Like Structure.}
We first investigate whether direct waveform learning produces an implicitly superimposed, payload-independent reference structure. Following prior statistical analyses of pilotless learned waveforms~\cite{ait2021trimming,ankireddy2025deepofdm}, we project fixed-channel TX waveforms onto an analysis-only $14\times32$ grid to make their time--frequency structure easier to interpret; this projection does not imply that the transmitter contains an OFDM resource grid. For cell $X_{s,k}$, $P^{\rm coh}_{s,k}=|\mathbb{E}_{\mathbf{c}}X_{s,k}|^2$ isolates the component that remains coherent across different coded payloads, whereas $P^{\rm data}_{s,k}=\mathbb{E}_{\mathbf{c}}|X_{s,k}-\mathbb{E}_{\mathbf{c}}X_{s,k}|^2$ measures payload-dependent variation. The resulting implicit-pilot power share, $\sum_{s,k}P^{\rm coh}_{s,k}/\sum_{s,k}(P^{\rm coh}_{s,k}+P^{\rm data}_{s,k})$, is $5.2\%$. As shown in Fig.~\ref{fig:tx_waveform_channel_modes} (a), the learned reference-like component exhibits a clear DC bias, consistent with the observation in~\cite{ye2021deep}. This payload-independent bias is learned automatically through end-to-end optimization and shifts the transmitted symbols away from an origin-centered, symmetric distribution. Such an implicit reference may help the receiver estimate channel-induced gain and track phase variations over time, thereby improving robustness to channel fading and time-varying phase distortions.

After subtracting the implicit pilot from each transmitted waveform, we analyze the remaining information-bearing signal. As shown in Fig.~\ref{fig:tx_waveform_channel_modes} (b), its power is distributed across nearly the entire frequency band, while placing relatively more emphasis on the central subcarriers and suppressing the two band edges. This broad spectral occupancy spreads the payload information over multiple frequencies and preserves frequency diversity, while the edge suppression helps limit out-of-band power leakage. We further observe that the power allocation is not perfectly symmetric but exhibits a channel-dependent spectral preference. As shown later in Fig.~\ref{fig:tx_waveform_spectrum}, this preference is correlated with the spectral gain of the underlying channel. These observations indicate that the NN learns to allocate both transmit power and bandwidth according to the channel condition, while autonomously developing adaptive signaling structures for specific channel fading.

\noindent$\blacksquare$ \textbf{Channel-Dependent Spectral Adaptation.}
Fig.~\ref{fig:tx_waveform_spectrum} fixes the payload and all non-channel conditions, removes the implicit pilot component above, and compares the information-bearing TX spectrum under 3 different channel responses. In the first two cases, the transmitter raises power around channel valleys and reduces it around stronger regions, producing channel--spectrum correlations of $-0.41$ and $-0.43$. The resulting pre-emphasis makes the effective received spectrum less uneven and reduces the chance that one spectral region loses most of its information. The flatter channel requires little compensation and gives $r=0.04$. This behavior suggests that \sysname learns a form of adaptive valley filling through end-to-end channel-conditioned training.
\vspace{-2mm}
\subsection{Ablation Study}\vspace{-2mm}
Table~\ref{tab:ablation} reports BER averaged over the tested $E_b/N_0$ values and user speeds. BER increases when we remove channel conditioning, replace layer-wise conditioning with one-time input concatenation, restore the resource-grid output, or replace the \sysname transmitter with an OFDM transmitter. \sysname achieves the lowest mean BER of $1.94\times10^{-2}$. These consistent trends show that each design contributes to the final performance: layer-wise channel conditioning enables better link adaptation. Direct time-domain synthesis avoids fixed OFDM grid constraints. Compared with conventional OFDM, the \sysname TX and RX learn a better adaptive waveform and a more effective decoding strategy, respectively.

\begin{table}[t]
\centering
\caption{Ablation Study.}\vspace{-3mm}
\label{tab:ablation}
\setlength{\tabcolsep}{4pt}
\renewcommand{\arraystretch}{0.94}
\scriptsize
\begin{tabular}{lcc}
\toprule
Variant & BER ($\times 10^{-2}$) & Change \\
\midrule
w/o channel conditioning & 2.32 & $+20\%$ \\
Concatenative conditioning & 2.47 & $+27\%$ \\
Resource-grid output & 2.61 & $+35\%$ \\
OFDM TX + \sysname RX & 4.87 & $+152\%$ \\
\midrule
\sysname (\sysname{}-TX + \sysname{}-RX) & \textbf{1.94} & -- \\
OFDM (OFDM-TX + OFDM-RX) & 7.15 & $+270\%$ \\
\bottomrule
\end{tabular}\vspace{-3mm}
\end{table}

\subsection{Computation Analysis}
Table~\ref{tab:computation} reports the combined transmitter and receiver cost per frame and the mean BER under estimated CFR. The two BER columns report the six-speed CDL-C reference ($\alpha=1$) and the 64-speed evaluation with channel aging, respectively. Relative to DeepOFDM, the Full model reduces mean BER by $25.1\%$ and $28.7\%$ in these two tests. The Small model uses $51.6\%$ fewer FLOPs and reduces mean BER by $14.0\%$ and $16.1\%$, respectively.

\begin{table}[t!]
\centering
\caption{Computational Complexity Comparison.}
\vspace{-2mm}
\label{tab:computation}
\setlength{\tabcolsep}{5.5pt}
\renewcommand{\arraystretch}{1.05}
\scriptsize
\begin{tabular}{lccc}
\toprule
\multirow{2}{*}{Method}
& \makecell[c]{GFLOPs per frame}
& \multicolumn{2}{c}{BER($\times 10^{-2}$)} \\
\cmidrule(lr){3-4}
& & No aging & Aged channel \\
\midrule
\sysname (Full)
& 5.05
& \textbf{1.934} ($-25.1\%$) & \textbf{1.826} ($-28.7\%$) \\
\sysname (Small)
& \textbf{1.54}
& 2.221 ($-14.0\%$) & 2.148 ($-16.1\%$) \\
DeepOFDM
& 3.19
& 2.583 & 2.561 \\
\bottomrule
\end{tabular}\vspace{-5mm}
\end{table}
\vspace{-3mm}
\section{Conclusion}
\label{sec:conclusion}
We present \sysname, an end-to-end channel-adaptive neural transceiver that directly maps coded bits to time-domain waveforms and jointly learns the corresponding decoding strategy for improved information transmission across diverse channel conditions. Without imposing a predefined waveform structure, \sysname can discover through learning the signaling structures best suited to different channels. We envision this work as opening a new direction for future communication systems, where signaling strategies can be automatically optimized for diverse environments and objectives, enabling more customized and secure communications.

\bibliographystyle{IEEEtran}
\bibliography{lib}
\end{document}